\documentclass[journal]{IEEEtran}

\usepackage{amsmath,amsfonts,amssymb}
\usepackage{algorithmic}
\usepackage{algorithm}
\usepackage{array}
\usepackage[caption=false,font=normalsize,labelfont=sf,textfont=sf]{subfig}
\usepackage{textcomp}
\usepackage{stfloats}
\usepackage{url}
\usepackage{verbatim}
\usepackage{graphicx}
\graphicspath{{Figures/}}
\usepackage{cite}
\usepackage{xcolor}
\usepackage[normalem]{ulem}

\begin{document}

\title{Synthesis of Integrated Bragg Gratings via Deep Learning}

\author{José~Ángel~Praena,~\IEEEmembership{Student~Member,~IEEE,}
        Guillermo~Gil,
        Fernando~Caballero,
        Luis~Merino, and~Alejandro~Carballar,~\IEEEmembership{Senior~Member,~IEEE}%
\thanks{J. Á. Praena, G. Gil, F. Caballero, and L. Merino are with the Service Robotics Lab, Ingeniería de Sistemas y Automática, Universidad Pablo de Olavide, Seville, Spain (e-mail: japrarod@upo.es; ggilgar@upo.es; fcaballero@upo.es; lmercab@upo.es).}%
\thanks{A. Carballar is with the Departamento de Ingeniería Electrónica, E.T.S. de Ingeniería, Universidad de Sevilla, Seville, Spain (e-mail: carballar@us.es).}%
\thanks{Manuscript received XXX XX, 2026; revised XXX XX, 2026.}}

\markboth{IEEE Photonics Journal,~Vol.~XX, No.~X, Month~2026}%
{Praena \MakeLowercase{\textit{et al.}}: Synthesis of Integrated Bragg Gratings via Deep Learning}

\maketitle

\begin{abstract}
The synthesis of Integrated Bragg Gratings (IBGs) refers to the process of determining their physical structure from a target spectral response. Traditionally, this problem has been addressed using iterative methods, which reconstruct an intermediate grating profile from the spectral data, requiring an additional step to obtain the physical geometry. However, these approaches face additional challenges in high-index-contrast integrated platforms such as silicon-on-insulator (SOI), where strong chromatic dispersion and a wavelength-dependent effective index must be accurately accounted for. In this work, we propose a framework based on deep learning for IBG synthesis in SOI that uses a convolutional neural network to predict physical grating parameters directly from the target spectral response---including both reflectivity and phase---operating as a fast complement to existing iterative methods. The forward problem is addressed using the Effective Refractive Index-based Transfer Matrix Method (ERI-TMM), which enables efficient and accurate generation of the training dataset. Validation on test cases demonstrates that the predicted designs successfully reproduce the target spectral responses.
\end{abstract}


\section{Introduction}

\IEEEPARstart{I}{ntegrated} Bragg Gratings (IBGs) are essential components in photonic integrated circuits (PICs) due to their ability to provide wavelength-selective reflection through periodic modulation of the effective refractive index $n_{\mathrm{eff}}$ along a waveguide. This capability enables a wide range of applications, from narrowband filtering and dispersion compensation to sensing and signal processing \cite{rivas2008,marpaung2019,kaushal2018}.

The synthesis of Bragg gratings---determining the physical structure from a desired spectral response---represents a demanding inverse problem. Traditional approaches rely on iterative inverse scattering algorithms such as the Layer Peeling Algorithm (LPA) \cite{skaar2001,feced1999,poladian2000,cheng2021}, which progressively reconstruct the grating index profile from the target spectral response. Depending on the formulation, this profile takes the form of either a coupling coefficient distribution \cite{skaar2001} or an effective refractive index profile \cite{feced1999}, both of which require an additional step to translate into physical grating geometry. While these methods are well-established for fiber Bragg gratings (FBGs) \cite{fernandezruiz2021}, their application to IBGs in high-index-contrast platforms such as SOI introduces additional 
difficulties: the wavelength-dependent $n_{\mathrm{eff}}$, which gives rise to strong 
chromatic dispersion, must be accurately accounted for \cite{simard2013spectral}, 
significantly increasing their computational cost. Furthermore, even recent deep learning approaches to Bragg grating reconstruction produce intermediate profiles rather than physical geometry directly \cite{cauchon2021}. 

Fundamentally, the LPA reconstructs a single scalar value per reflectometric sample — either the coupling coefficient or the effective index — and therefore cannot account for the wavelength dependence of $n_{\mathrm{eff}}$ \cite{skaar2001,feced1999,poladian2000}. Dispersion-corrected variants of the LPA have been proposed, including formulations based on a global group-index correction \cite{cheng2021} and iterative algorithms with more comprehensive dispersion engineering for high-index-contrast platforms \cite{zhu2018}. However, these approaches rely on a spatially uniform dispersion correction and do not account for the local, geometry-dependent $n_{\mathrm{eff}}(\lambda, w(z))$ that varies along the IBG as the waveguide width changes. As a result, the LPA is not the inverse of a dispersive forward model such as the ERI-TMM \cite{praena2025}, and we are not aware of a deterministic synthesis method that correctly inverts a wavelength-dependent analysis. This fundamental gap motivates the proposed deep learning approach.

Recent advances in artificial intelligence have demonstrated the capability of deep learning (DL) to address complex inverse design problems in photonics. Neural networks can learn intricate nonlinear mappings between input and output spaces, offering a complementary approach to traditional iterative methods. Although some studies have explored DL-based inverse design for FBGs \cite{hegde2020,adibnia2025} and other photonic structures \cite{molesky2018,hammond2019}, the application to IBGs in SOI remains relatively unexplored. Moreover, previous DL approaches have primarily focused on reflectivity spectra, while phase information---critical for dispersion control and signal processing applications---has not, to our knowledge, been addressed by existing deep learning approaches \cite{cauchon2021,adibnia2025,yu2024}.

The generation of comprehensive training datasets represents a further practical obstacle. Experimental data is difficult to obtain at the scale required for deep learning, and conventional electromagnetic simulations are prohibitively time-consuming \cite{taflove2010,so2020}. An efficient forward modeling method is therefore essential to make the DL approach practically viable.

To address these challenges, this work introduces a DL-based framework for IBG synthesis in SOI that predicts physical grating parameters directly from a target spectral response (reflectivity and phase), eliminating the intermediate profile reconstruction step required by traditional methods. The forward modeling is based on the Effective Refractive Index Transfer Matrix Method (ERI-TMM), which serves a dual purpose: enabling efficient large-scale dataset generation, and providing immediate spectral verification of predicted designs.

To enable rigorous validation of the proposed methodology, this work focuses on a specific but practically relevant class of IBG designs: raised-cosine apodized gratings with linear chirp and corrugation width modulation. Validation demonstrates that all predicted designs successfully reproduce the target spectral responses across the explored parameter space.

The remainder of this paper is organized as follows: Section II describes the ERI-TMM forward modeling and dataset generation. Section III presents the deep learning architecture and training methodology. Section IV details the parameter space exploration. Section V presents the validation results, and Section VI provides concluding remarks.

\section{Analysis of IBGs: ERI-TMM Method}
\label{sec:eri-tmm}

Integrated Bragg Gratings are optical structures that introduce a periodic variation of the effective refractive index $n_{\mathrm{eff}}(z)$ along a waveguide to induce wavelength-selective reflection via distributed interference \cite{cheng2021}. This variation can be modulated through techniques such as apodization or chirp, making IBGs key components for filtering \cite{simard2015}, dispersion compensation \cite{li2023}, and signal shaping in photonic integrated circuits \cite{rivas2008,bazargani2016}.

The direct analysis problem consists of calculating the spectral response---namely reflectivity and phase as functions of wavelength---given a set of physical parameters describing the grating. Various modeling techniques exist for this task, including Coupled Mode Theory (CMT) \cite{huang1994,yariv1973}, finite-difference time-domain (FDTD) and the Transfer Matrix Method (TMM). Among them, TMM is particularly well-suited for layered optical structures due to its versatility and efficiency \cite{yeh2005,macleod2018}.

This work employs a variant of TMM adapted to the context of integrated photonics, referred to as ERI-TMM \cite{praena2025}, which enables precise and fast simulation of IBG spectra based on realistic waveguide parameters in SOI platforms, where high refractive index contrast and chromatic dispersion must be accurately considered.

\subsection{Geometric Definition and Parametrization}
\label{sec:geometry}

The modulation of $n_{\mathrm{eff}}$ is achieved through geometric perturbations of the waveguide structure. In corrugation width modulation (CWM) \cite{wang2014,cheng2021}, the most common implementation in integrated photonics, the waveguide width is periodically varied along the propagation direction. The width function $W(z)$ governs the spatial variation of the effective index along the IBG and can be expressed as:
\begin{equation}
\label{eq:width-function}
W(z) = W_0 + \Delta W(z)
\end{equation}
\begin{equation}
\label{eq:delta-w}
\Delta W(z) = \Delta W_{\max} \cdot \text{square}\left(\int_0^z \frac{2\pi}{\Lambda_B(z')} \, dz'\right) \cdot A(z)
\end{equation}
where $W_0$ is the baseline waveguide width (typically 500~nm for single-mode SOI waveguides at 1550~nm), $\Delta W_{\max}$ is the maximum perturbation amplitude, square($\cdot$) represents a rectangular periodic function with unit amplitude, $\Lambda_B(z)$ is the local Bragg period (which may vary spatially to implement chirp), and $A(z)$ is the apodization envelope function that controls the longitudinal variation of the effective index contrast\footnote{Readers familiar with coupled-mode theory (CMT) may recognize this as equivalent to the ``coupling strength'' or ``coupling coefficient'' commonly used in CMT formulations.} $\Delta n_{\text{eff}}(z)$ along the grating.

The key design criterion for Bragg gratings is the Bragg condition, which determines the wavelength at which maximum reflection occurs due to constructive interference:
\begin{equation}
\label{eq:bragg-condition}
\lambda_B = 2 \cdot n_{\text{eff}}(\lambda_B, W_0(z)) \cdot \Lambda_B
\end{equation}
where $n_{\mathrm{eff}}$ depends on both the wavelength and the geometry of the waveguide. In high-index-contrast platforms such as SOI, the chromatic dispersion of $n_{\mathrm{eff}}$ must be carefully accounted for, as it significantly affects the spectral response.

This study focuses on raised-cosine apodized IBGs with linear chirp capability and rectangular perturbation profile \cite{praena2024chirp}. The apodization function is defined as
\begin{equation}
\label{eq:apodization}
A(z) = \cos^2\left(\frac{2\pi z}{2L} + \frac{\pi}{2}\right)
\end{equation}
where $L$ is the total grating length\footnote{The expression is kept unsimplified to emphasize the raised-cosine physical interpretation.}. This apodization profile provides effective sidelobe suppression while maintaining relatively simple geometric implementation. Linear chirp is achieved by allowing $\Lambda_B$ to vary linearly from an initial value $\Lambda_{B,i}$ at $z = 0$ to a final value $\Lambda_{B,f}$ at $z = L$.

\begin{figure}[!t]
\centering
\includegraphics[width=3.5in]{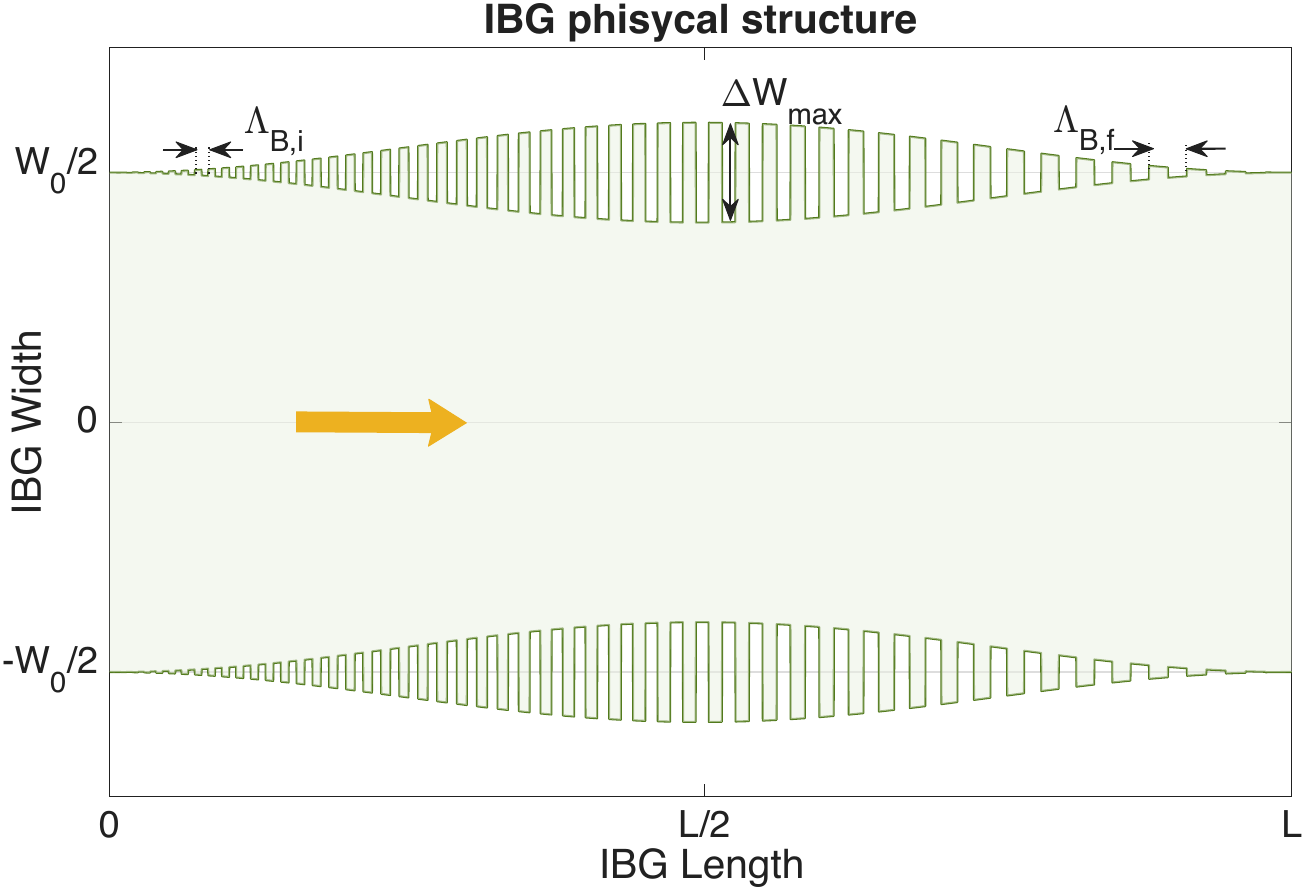}
\caption{Schematic representation of a chirped apodized IBG in SOI with corrugation width modulation and rectangular perturbation profile. The raised-cosine apodization envelope modulates the corrugation amplitude, with the Bragg period increasing linearly from $\Lambda_{B,i}$ at the input to $\Lambda_{B,f}$ at the output over a total grating length $L$. The baseline waveguide width is $W_0$, and $\Delta W_{\max}$ indicates the maximum perturbation amplitude. The orange arrow represents the propagation direction of the incident light. (Dimensions are exaggerated for clarity).}
\label{fig:ibg_structure}
\end{figure}

Fig.~\ref{fig:ibg_structure} illustrates the geometric structure of a chirped apodized IBG, showing the key design parameters that fully define the grating configuration.

\subsection{ERI-TMM Computational Framework}
\label{sec:tmm-framework}

The ERI-TMM discretizes the grating into a sequence of uniform segments of width $\Delta z$, each characterized by a constant effective index $n_{\mathrm{eff},i}$ computed from the local waveguide width $W_i$ using eigenmode solvers or pre-computed dispersion curves \cite{lumerical2023,snyder2000}. Within this framework, the complex reflection and transmission coefficients are calculated using 2×2 transfer matrices.

For each segment $i$, a local transfer matrix $M_i$ is calculated, which captures both the phase evolution within the segment and the reflection and transmission at the interfaces due to index discontinuities. This matrix can be expressed as:
\begin{equation}
\label{eq:local-matrix}
M_i = P_i \cdot D_i
\end{equation}
where $P_i$ accounts for propagation phase accumulation within the segment and $D_i$ represents the discontinuity matrix of the interface based on Fresnel coefficients adapted for guided waves. The global transfer matrix $M_T$ is obtained by cascading the individual segment matrices:
\begin{equation}
\label{eq:global-matrix}
M_T = M_1 \cdot M_2 \cdot \ldots \cdot M_{N-1} \cdot M_N
\end{equation}
From $M_T$, the complex reflection and transmission transfer functions $H_r(\lambda)$ and $H_t(\lambda)$ are obtained. Specifically, the complex reflection coefficient is defined as $r = H_r(\lambda)$, from which the reflectivity $R(\lambda) = |r|^2$ and the phase response $\phi(\lambda) = \arg(r)$ are extracted as functions of wavelength.

\subsection{Computational Efficiency and Prediction Verification}
\label{sec:validation}

A critical advantage of the ERI-TMM is its computational efficiency compared to full-wave electromagnetic solvers \cite{praena2025}. When implemented on a standard laptop computer\footnote{MacBook Pro with Apple M4 chip, MATLAB, CPU-only execution (no GPU acceleration or parallelization).}, each IBG simulation requires approximately 1.6 seconds to compute the spectral response across 257 wavelength points spanning 1500--1600~nm, making it well-suited for generating the large-scale datasets required for deep learning training without requiring high-performance computing infrastructure.

This same computational efficiency also serves a second, distinct purpose. Beyond dataset generation, ERI-TMM enables immediate spectral verification of predicted designs, allowing direct comparison between target and achieved responses without requiring computationally demanding electromagnetic simulations, as demonstrated in Section~\ref{sec:spectral_validation}.

\subsection{Impact of Chromatic Dispersion on Spectral Accuracy}
\label{sec:exp-validation}

\begin{figure}[!t]
\centering
\includegraphics[width=\columnwidth]{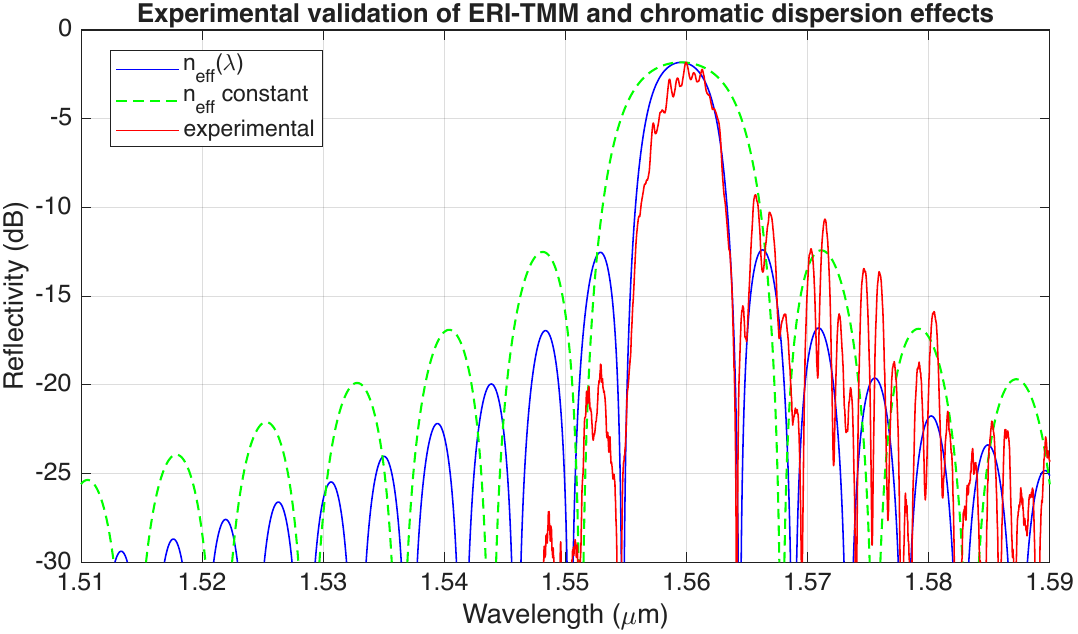}
\caption{Comparison between experimental and simulated reflectivity spectra of a uniform IBG fabricated in SOI technology with $\Lambda_B = 317$~nm, $L = 200\Lambda_B$ and $\Delta W_{\max} = 10$~nm. The experimental measurement (red line) is compared against ERI-TMM simulations using wavelength-dependent $n_{\mathrm{eff}}(\lambda)$ (blue line) and assuming constant $n_{\mathrm{eff}}$ (green dashed line).}
\label{fig:exp_validation}
\end{figure}

The ERI-TMM has been validated against experimental measurements from fabricated SOI devices \cite{praena2023}, demonstrating close agreement in spectral features including peak reflectivity, Bragg wavelength position and bandwidth. This validation process also provided experimental evidence of the importance of accounting for the wavelength-dependent effective index $n_{\mathrm{eff}}(\lambda, w)$ in high-index-contrast SOI platforms \cite{praena2025}. Fig.~\ref{fig:exp_validation} illustrates both aspects simultaneously: the simulation using wavelength-dependent $n_{\mathrm{eff}}(\lambda)$ closely reproduces the experimental response, while the simulation assuming constant $n_{\mathrm{eff}}$ shows a significantly broader main lobe and a shifted Bragg wavelength, confirming that chromatic dispersion cannot be neglected in SOI platforms.

\section{Convolutional Network}
\label{sec:network}

This section describes the design process for the neural network used to predict the most suitable Bragg grating geometry for a given desired spectral response, both in reflectivity and phase. First, the inputs and outputs of the network are defined. Next, an overview of the overall network structure and the rationale behind the design is presented. Finally, the training process is explained, including all relevant hyperparameters.

\subsection{Network Inputs and Outputs}
\label{sec:inputs-outputs}

As the main objective of the neural network is to predict a suitable Bragg grating geometry for a certain reflectivity and phase spectral response, its input should completely define them. To do this, both spectra are sampled at $k$ equidistant wavelengths between 1500 and 1600~nm, yielding an input of $2k$ parameters ($k$ reflectivity samples and $k$ phase samples). This work employs $k=257$ samples ($2^8 + 1$) for the experiments, which ensures that the middle sample corresponds exactly to 1550~nm. The neural network training approach developed works with any desired number of samples, automatically adapting the resulting neural network.

Continuing with the neural network output parameters, four parameters are selected that, once predicted by the network, completely define the final chirped apodized Bragg grating: the initial Bragg period (in nm), the final Bragg period (in nm), the total Bragg grating length (as number of Bragg periods), and the maximum perturbation width (in nm). This parametrization, combined with the fixed raised-cosine apodization profile described in Section~\ref{sec:geometry}, fully specifies the IBG structure.

\subsection{Network Structure}
\label{sec:structure}

\begin{figure*}[!t]
\centering
\includegraphics[width=\textwidth]{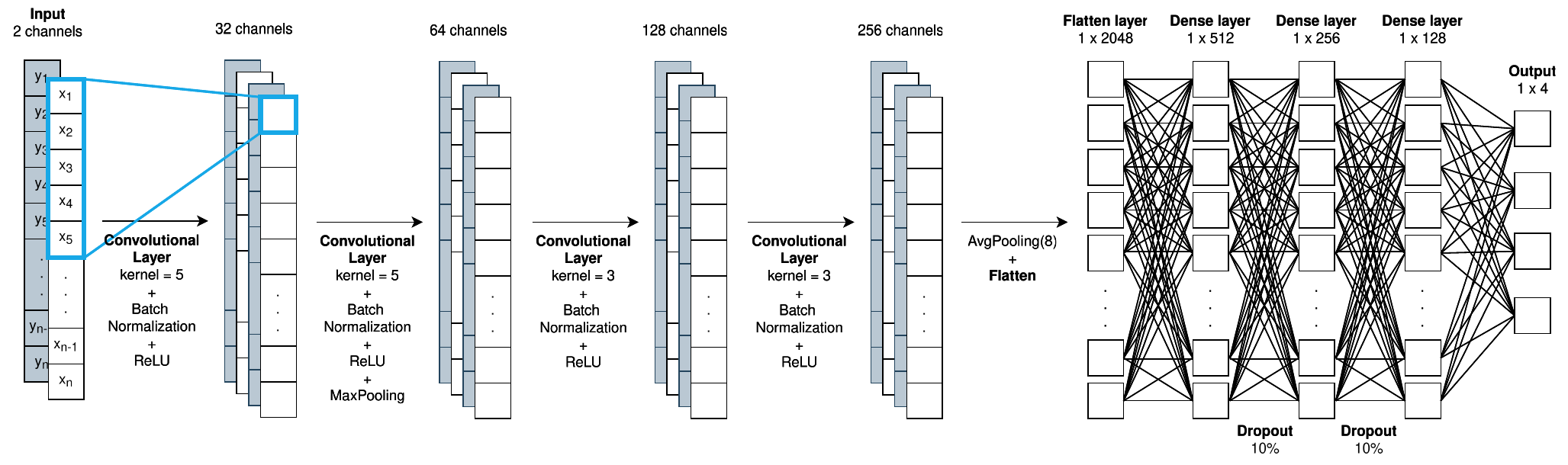}
\caption{Architecture of the convolutional neural network specifically designed for IBG synthesis.}
\label{fig:nn_struct}
\end{figure*}

When selecting the most suitable neural network structure for this task, it is important to take advantage of all the possible information contained in the input parameters. Fig.~\ref{fig:nn_struct} shows the proposed network structure. The reflectivity and phase samples are organized as two different input channels. This ensures that the network recognizes them as two separate information sources and prevents the network from establishing relationships between the last reflectivity values and the first phase values, which otherwise would be adjacent.

The first four layers of the network are convolutional layers, which are designed to extract features from input data by applying convolution operations using small filters (also named ``kernels'') that slide across both input channels. These layers extract information not only from the discretized values themselves but also from the relative positions of those values with respect to the neighboring samples. This helps the network interpret the inputs as a spectrum, rather than as independent samples.

The four convolutional layers progressively increase the number of channels in the network to 256. Each channel employs an independent kernel, enabling the network to extract distinct features from the input data. Additional supporting layers between convolutions---including normalization and maxpooling layers---mitigate scaling issues and prevent overfitting, thereby enhancing generalization performance. The network also has ReLU activation layers, which are widely used in modern networks as they allow complex relationships between inputs to be learned thanks to their non-linearity \cite{nair2010,glorot2011}.

Once the network has learned a wide number of features from the input, they should be condensed into the four outputs previously defined. For that to happen, the channels should first be flattened into a single string of neurons, and then progressively condensed into the desired output using four fully-connected dense layers. These dense layers progressively reduce the dimensionality from several thousand neurons to the final four geometric parameters. The gradual dimensional reduction allows the network to combine high-level features hierarchically, learning complex non-linear mappings between spectral features and IBG structural parameters, thereby improving generalization and prediction accuracy.

Dropout layers are also introduced within the dense layers. By randomly deactivating a certain percentage of neurons during each training iteration, these layers manage to distribute network learning over all neurons more equally, preventing overfitting and increasing network generalization capacity.

\subsection{Training Process}
\label{sec:training}

The network is trained by providing correct input-output samples generated using the ERI-TMM described in Section~\ref{sec:eri-tmm}. The complete dataset generation process and parameter space exploration are detailed in Section~\ref{sec:dataset}. For the training process, 20\% of the samples are first separated to be used for testing. From the remaining samples, another 20\% is excluded from the training batch to be used as validation samples. This results in a 64/16/20 distribution for training/validation/testing.

Training is performed using iterative backpropagation with a fixed number of batched samples and a Mean Squared Error (MSE) loss function. The batch size directly impacts network performance and will thus be explored during the hyperparameter optimization described in Section~\ref{sec:results}. The training process does not use a fixed number of epochs. Instead, a patience-based early stopping approach is employed \cite{prechelt1998}, in which the training process ends once 10 consecutive epochs occur without reducing the validation loss. The model with the minimum validation loss is then selected as the final trained model. This method optimizes the number of training epochs, reducing overall training time while preventing overfitting.

For the training process to consider each geometric parameter of the Bragg grating as equally important, input and output normalization is necessary. This substantially improves performance, since some of the parameters span several orders of magnitude, which would otherwise cause problems when using an MSE loss function. The normalization parameters (means and standard deviations) computed during the training process must also be applied when querying the neural network for predictions and, therefore, should be stored with the final trained model.
\section{Dataset Generation}
\label{sec:dataset}

\subsection{Parameter Space Definition}
\label{sec:param-space}

The training dataset for the deep learning inverse design framework is constructed by systematically exploring the geometric parameter space of chirped, raised-cosine apodized IBGs with corrugation width modulation. As described in Section~\ref{sec:geometry}, the corrugation profile follows a square wave function with 50\% duty cycle, while the raised-cosine envelope modulates the effective index contrast along the grating length. Four independent geometric parameters fully define each grating configuration:

\begin{itemize}
\item \textbf{Initial Bragg period} ($\Lambda_{B,i}$): The Bragg period at the grating input ($z = 0$)
\item \textbf{Final Bragg period} ($\Lambda_{B,f}$): The Bragg period at the grating output ($z = L$)
\item \textbf{Grating length} ($L$): Total physical length expressed in number of Bragg periods
\item \textbf{Maximum perturbation width} ($\Delta W_{\max}$): Peak amplitude of the corrugation width modulation
\end{itemize}

To ensure adequate coverage of practically relevant design scenarios while maintaining computational feasibility, the parameter ranges shown in Table~\ref{tab:parameter_ranges} are defined.

\begin{table}[!t]
\centering
\caption{Parameter Ranges for the IBG Dataset Generation}
\label{tab:parameter_ranges}
\begin{tabular}{lccc}
\hline
\textbf{Parameter} & \textbf{Range} & \textbf{Unit} & \textbf{Values}\\
\hline
$\Lambda_{B,i}$ & 312--318 & nm & 7 \\
$\Lambda_{B,f}$ & 312--318 & nm & 7 \\
$L$ & 500--1500 & periods & 101 \\
$\Delta W_{\max}$ & 5--15 & nm & 11 \\
\hline
\end{tabular}
\end{table}

These ranges are selected on the basis of typical design constraints for SOI photonic platforms with 220~nm thick silicon waveguides. The Bragg period range corresponds to operation near 1550~nm wavelength with effective index variations typical of strip waveguides. Configurations with $\Lambda_{B,i} = \Lambda_{B,f}$ represent unchirped gratings, while $\Lambda_{B,i} < \Lambda_{B,f}$ yield linearly chirped gratings. The grating length range spans from short devices ($L = 500$ periods, $\sim$150~$\mu$m physical length, for a representative Bragg period of 316~nm) to longer structures suitable for narrowband filtering applications. The perturbation width range is selected to remain within standard fabrication tolerances \cite{lu2017,bojko2011}.

The complete parameter space comprises 28 valid combinations of Bragg periods (with $\Lambda_{B,i} \leq \Lambda_{B,f}$) multiplied by 101 grating lengths and 11 perturbation widths, yielding $28 \times 101 \times 11 = 31{,}108$ possible configurations.

For rigorous external validation, 36 specific configurations are systematically excluded from the training dataset and reserved as a hold-out test set, as shown in Table~\ref{tab:holdout_configs}. This hold-out strategy tests the network's ability to interpolate within the parameter space.

\begin{table}[!t]
\centering
\caption{Hold-Out Test Configurations Excluded from the Training Dataset}
\label{tab:holdout_configs}
\begin{tabular}{lccc}
\hline
\textbf{Parameter} & \textbf{Values} & \textbf{Unit} & \textbf{Number} \\
\hline
$\Lambda_{B,i}$ & 312 & nm & 1 \\
$\Lambda_{B,f}$ & 314, 316, 318 & nm & 3 \\
$L$ & 800, 1000, 1200, 1500 & periods & 4 \\
$\Delta W_{\max}$ & 5, 10, 15 & nm & 3 \\
\hline
\multicolumn{4}{l}{\textbf{Total hold-out configurations:} $1 \times 3 \times 4 \times 3 = 36$} \\
\end{tabular}
\end{table}

\subsection{ERI-TMM Simulation Campaign}
\label{sec:simulation}

Each of the 31,072 training configurations is simulated using the ERI-TMM method described in Section~\ref{sec:eri-tmm} to generate the corresponding spectral response. For each configuration, the simulation computes the following:

\begin{itemize}
\item \textbf{Reflectivity} $R(\lambda)$: Power reflection coefficient expressed in dB scale, calculated as $R_{\text{dB}} = 10 \log_{10}(|r|^2)$, where $r$ is the complex reflection coefficient
\item \textbf{Phase} $\phi(\lambda)$: Unwrapped phase of the complex reflection coefficient in radians
\end{itemize}

\begin{figure*}[!t]
\centering
\setlength{\fboxsep}{0pt}
\setlength{\fboxrule}{0pt}
\begin{tabular}{@{}c@{\hspace{0.02\textwidth}}c@{}}
\makebox[0.48\textwidth][r]{%
    \includegraphics[width=0.48\textwidth]{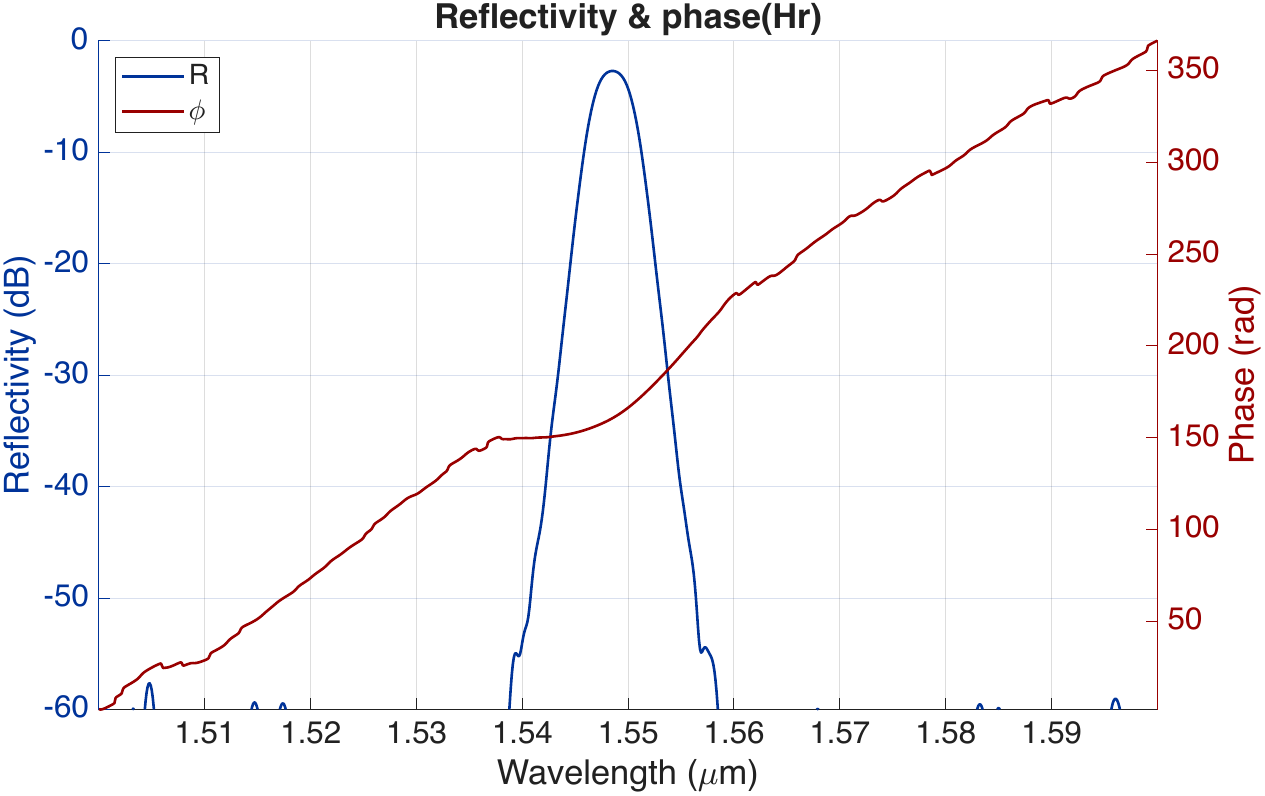}%
    \llap{\raisebox{0.1cm}{(a)\hspace{0.1cm}}}}
&
\makebox[0.48\textwidth][r]{%
    \includegraphics[width=0.48\textwidth]{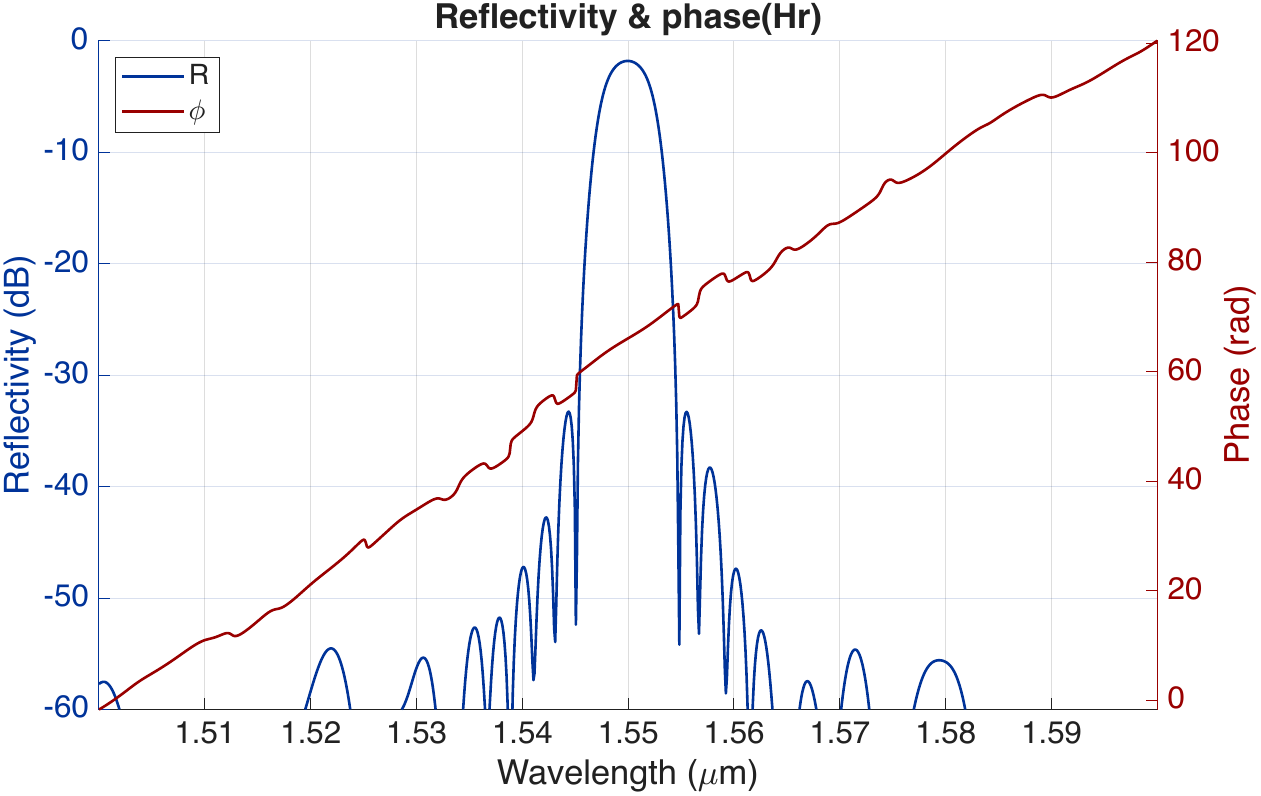}%
    \llap{\raisebox{0.1cm}{(b)\hspace{0.1cm}}}}
\end{tabular}
\caption{Representative spectral responses from the training dataset. (a) Chirped apodized IBG: $\Lambda_{B,i}=314$~nm, $\Lambda_{B,f}=317$~nm, $L=1000$, $\Delta W_{\max}=5$~nm. (b) Apodized IBG: $\Lambda_{B}=316$~nm, $L=400$, $\Delta W_{\max}=10$~nm.}
\label{fig:spectral_examples}
\end{figure*}

Both quantities are evaluated at 257 equidistant wavelength points spanning 1500--1600~nm, a range that covers the main reflection band for all configurations in the parameter space. Fig.~\ref{fig:spectral_examples} shows representative examples of the generated spectral responses.

The dataset generation using the ERI-TMM required approximately 14 hours for the complete training set (31,072 samples). This efficiency is critical: conventional electromagnetic solvers such as FDTD typically require 8--12 hours for each simulation of the dataset for integrated photonic devices \cite{hammond2019}, making large-scale dataset generation via FDTD computationally prohibitive. For reference, Adibnia et al.~\cite{adibnia2025} report that generating a comparable dataset via FDTD required approximately one month using three high-performance computers, though this corresponds to their forward model dataset rather than a direct synthesis equivalent. The reported times establish a baseline for future studies and demonstrate that practical dataset generation can be accomplished on readily available hardware, with a dataset size comparable to those employed in recent deep learning studies for photonic inverse design \cite{hammond2019,adibnia2025}.

The resulting dataset is stored as a matrix of dimensions $[31{,}072 \times 518]$, where each row contains:

\begin{itemize}
\item Columns 1--4: The four geometric parameters $[\Lambda_{B,i}, \Lambda_{B,f}, L, \Delta W_{\max}]$
\item Columns 5--261: Reflectivity $R(\lambda)$ in dB at 257 wavelength points
\item Columns 262--518: Unwrapped phase $\phi(\lambda)$ in radians at 257 wavelength points
\end{itemize}

\section{Results and Validation}
\label{sec:results}

\subsection{Training Performance and Network Metrics}

Achieving good performance when training a neural network requires an initial hyperparameter optimization. In this case, three hyperparameters were optimized: the training batch size, the learning rate and the weight decay rate. For this process, we used Optuna \cite{akiba2019}, a hyperparameter optimization tool that provides an automated search for optimal values by looping through the initial training iterations, selecting the best combinations based on the validation loss after the first 20 epochs. The optimization range and final values are shown in Table~\ref{tab:hyper_opt}.

\begin{table}[!t]
\centering
\caption{Hyperparameter Optimization}
\label{tab:hyper_opt}
\begin{tabular}{lcc}
\hline
\textbf{Hyperparameter} & \textbf{Opt. Range} & \textbf{Optimized Value}\\
\hline
Batch Size & 16, 32, 64 & 16 \\
Learning Rate & $[10^{-4}, 10^{-2}]$ & $7.20 \times 10^{-4}$ \\
Weight Decay & $[10^{-6}, 10^{-3}]$ & $3.49 \times 10^{-6}$ \\
\hline
\end{tabular}
\end{table}

\begin{figure}[!t]
\centering
\includegraphics[width=0.7\columnwidth]{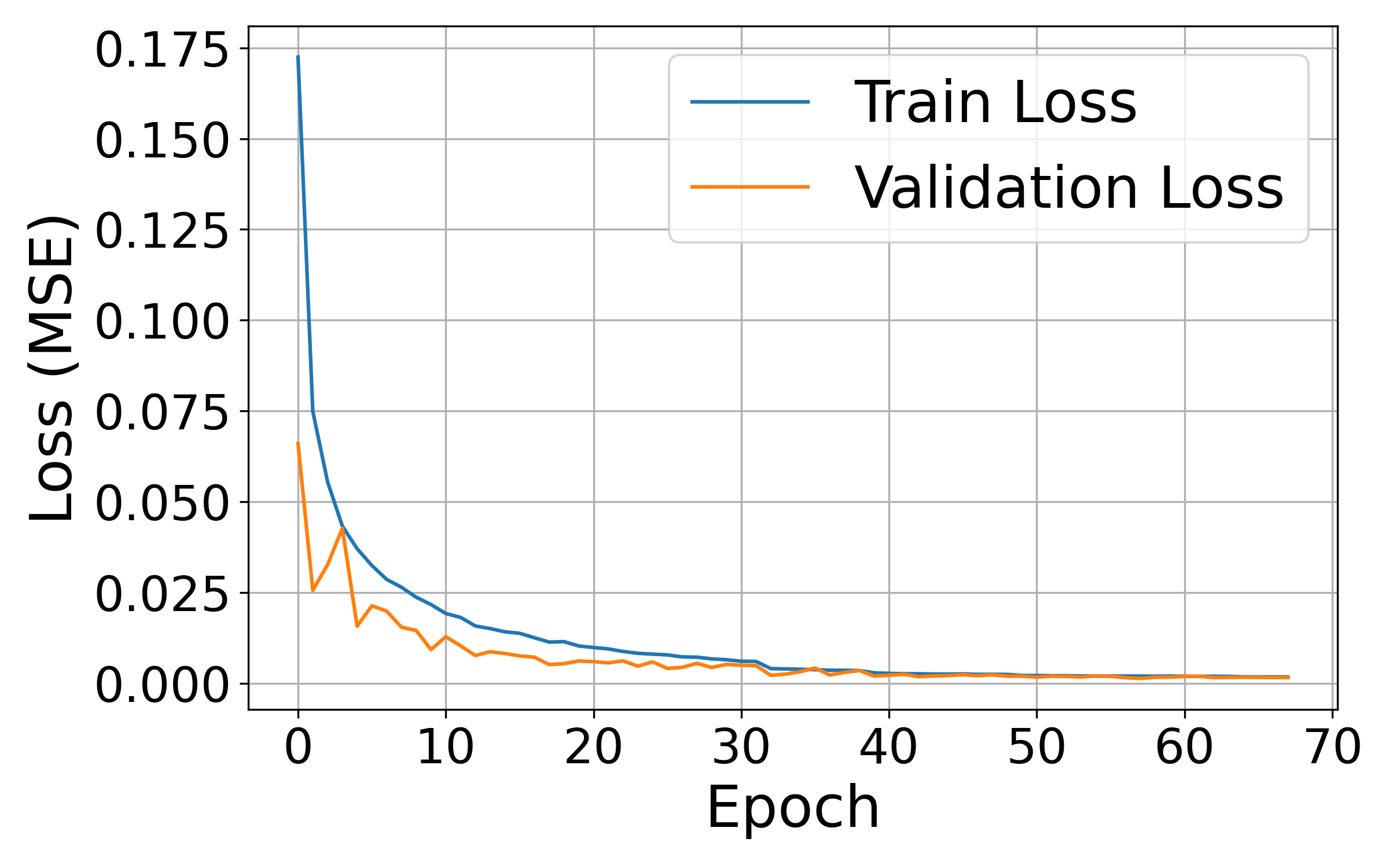}
\caption{Training and validation normalized loss curves (MSE) for the proposed optimized model.}
\label{fig:loss_curves}
\end{figure}

Once the training process is tuned, the final training process can be performed. Fig.~\ref{fig:loss_curves} shows the normalized loss curves of the training process for the proposed optimized model. It can be seen that both the train and validation loss metrics rapidly converge towards small values, with a final normalized validation loss of 0.0016. Due to prenormalization of the training samples, taking the MSE as the main loss metric prioritizes having similar and small relative errors for each parameter. This will be shown in the next subsection as part of the test results.

The training time depends on the number of epochs determined by the early stopping criterion. For the final 73 epoch training process, using 19,884 training samples divided into batches of 16 as shown in Table~\ref{tab:hyper_opt}, the total training time was under 6 minutes, with a mean training time per epoch of 5.70 seconds. The training was performed on GPU using CUDA\footnote{https://docs.nvidia.com/cuda/}, which provides a significant improvement over CPU-based training.

Finally, once trained, the network performs inference in approximately 0.5~ms per design on a standard laptop with GPU acceleration (Intel Core i7, 32~GB RAM, NVIDIA GeForce RTX 4060 Laptop). For reference, applying the LPA to synthesize an equivalent fiber Bragg grating (FBG) of the same nominal length---the design problem the algorithm was originally developed for, with no chromatic dispersion to account for---requires approximately 98 seconds for $L = 800$ periods and 185 seconds for $L = 1500$ periods (Apple M2 Max processor, 32~GB RAM), a speedup of more than five orders of magnitude, with an inference time that is independent of grating length or complexity.

\begin{figure}[!t]
\centering
\includegraphics[width=\columnwidth]{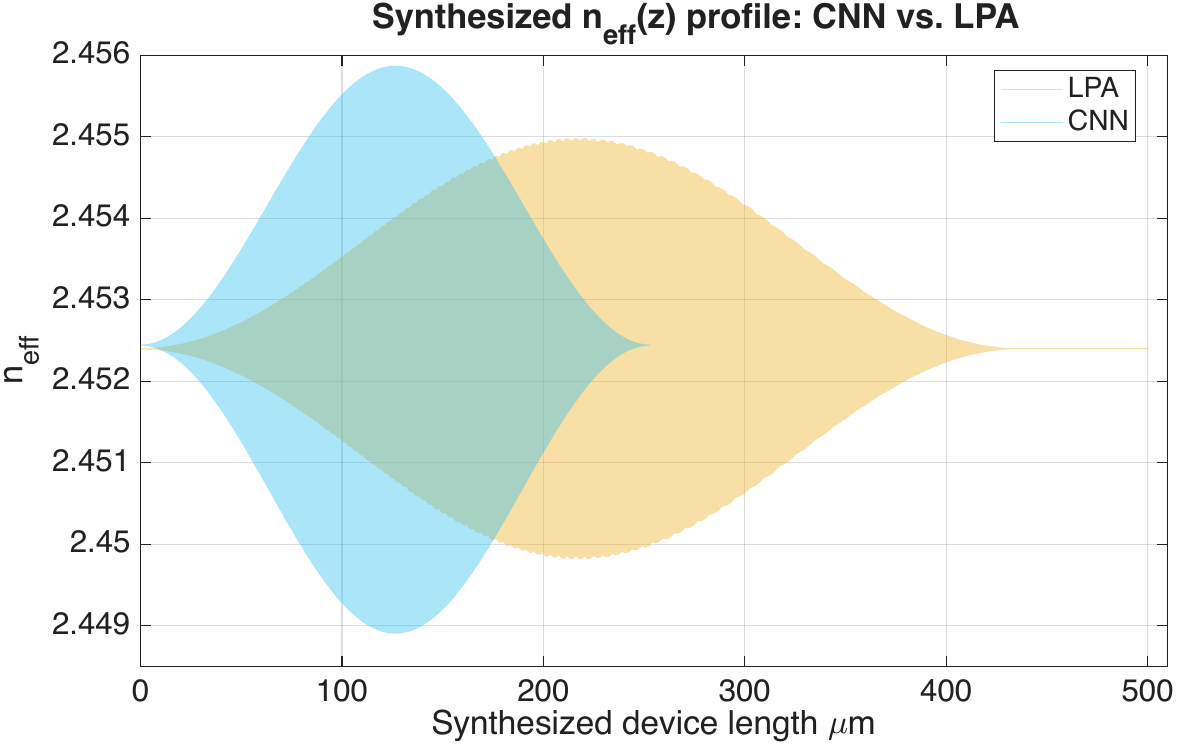}
\caption{Comparison of the $n_{\mathrm{eff}}$ perturbation profiles synthesized 
by the CNN and reconstructed by the LPA for the same hold-out case 
($\Lambda_{B,i} = 312$~nm, $\Lambda_{B,f} = 316$~nm, $L = 800$ periods, 
$\Delta W_{\max} = 5$~nm).}
\label{fig:neff_cnn_vs_lpa}
\end{figure}

Unlike the FBG benchmark above, when applied to the actual IBG hold-out designs 
addressed in this work, the LPA cannot account for the wavelength dependence of 
$n_{\mathrm{eff}}$ and instead reconstructs a grating roughly twice as long as 
the target, taking correspondingly longer to run, as illustrated in 
Fig.~\ref{fig:neff_cnn_vs_lpa}. While the CNN correctly recovers a grating of 
the target length ($\approx$252~$\mu$m $=$ 800 periods), the LPA reconstructs 
a grating roughly twice as long ($\approx$500~$\mu$m) with a lower perturbation 
amplitude --- a direct consequence of its inability to account for the wavelength 
dependence of $n_{\mathrm{eff}}$ during reconstruction. This near two-fold 
increase in both reconstructed length and runtime provides a direct, quantitative 
confirmation that the LPA is not the correct inverse of a dispersive forward 
model such as the ERI-TMM, reinforcing the computational advantage of the proposed DL approach.

\subsection{Prediction Accuracy on Geometric Parameters}

The trained network is evaluated on the 36 hold-out test configurations that were systematically excluded from the training dataset. For each test case, the network receives the target spectral response (reflectivity and phase) as input and predicts the four geometric parameters that define the IBG structure as ouput. These predicted parameters are then input to the ERI-TMM to reconstruct the spectral response, enabling direct comparison with the original target spectrum.

It is important to recognize that the IBG inverse design problem may not have a unique solution \cite{wiecha2021}. Multiple parameter combinations can produce similar spectral responses, particularly when considering the interplay between grating length, perturbation amplitude and apodization characteristics. Therefore, the ultimate validation criterion is the quality of the reconstructed spectral response---as presented through direct spectral comparison in Section~\ref{sec:spectral_validation}---rather than exact geometric parameter matching. 

Accordingly, the parameter error analysis presented here serves primarily as a complementary metric to assess the network's learning consistency and to provide insight into the prediction uncertainties.

Table~\ref{tab:prediction_errors} summarizes the prediction errors for all four geometric parameters in the complete set of 36 test cases. The results demonstrate high prediction accuracy.

\begin{table}[!t]
\centering
\caption{Prediction Errors for the 36 Hold-Out Test Set Configurations}
\label{tab:prediction_errors}
\begin{tabular}{lcccc}
\hline
\textbf{Parameter} & \textbf{MAE} & \textbf{RMSE} & \textbf{Max} & \textbf{Rel.} \\
\hline
$\Lambda_{B,i}$ [nm] & 0.005 & 0.007 & 0.013 & 0.0016\% \\
$\Lambda_{B,f}$ [nm] & 0.012 & 0.015 & 0.034 & 0.0038\% \\
$L$ [periods] & 13.10 & 15.99 & 37.15 & 1.164\% \\
$\Delta W_{\max}$ [nm] & 0.241 & 0.283 & 0.539 & 2.410\% \\
\hline
\end{tabular}
\end{table}

Bragg period parameters ($\Lambda_{B,i}$ and $\Lambda_{B,f}$) are predicted with high accuracy, achieving mean absolute errors below 0.012~nm, ensuring that the predicted gratings operate at the intended Bragg wavelength with negligible spectral shift. The maximum errors observed for these parameters are more than two orders of magnitude smaller than typical fabrication variations in state-of-the-art SOI photonic platforms \cite{bogaerts2019layout,selvaraja2010,zortman2010}.

Grating length ($L$) predictions exhibit a MAE of 13.10 periods and an RMSE of 15.99 periods, corresponding to approximately 4.1~$\mu$m and 5.1~$\mu$m in physical length, respectively, for a representative Bragg period of 316~nm. The relative error of 1.164\% demonstrates good accuracy for deep learning-based inverse design.

The perturbation width ($\Delta W_{\max}$) is predicted with a mean absolute error of 0.241~nm and an RMSE of 0.283~nm, representing a relative error of 2.410\%. Although this relative error is larger than those of the Bragg period and grating length parameters, it reflects the inherent ambiguity of the inverse problem, as discussed above.

For an overall assessment, the Mean Absolute Percentage Error (MAPE) is computed as the average of the relative errors across all four predicted geometric parameters, yielding 0.895\%, indicating high prediction accuracy. For reference, MAPE values in a similar range have been reported in other deep learning-based inverse design problems in photonics, such as the 1.40\% reported by Cauchon et al.~\cite{cauchon2021} for the reconstruction of contra-directional couplers, although direct comparison is not meaningful given the differences in device type between the two studies. Beyond numerical accuracy, the present approach predicts physical grating geometry directly and incorporates phase information as both input and validation criterion---features not addressed in prior works \cite{cauchon2021,adibnia2025,yu2024}.

To further establish that the convolutional architecture provides meaningful improvement over simpler approaches, its performance is compared against a $1$-nearest-neighbour ($1$-NN) baseline that selects, for each target spectrum, the closest match in the training set based on combined spectral distance (reflectivity and phase, equally weighted). This baseline is evaluated on the same 36 hold-out cases, and the comparison is repeated using reduced training sets (50\%, 25\%, and 12.5\% of the original 31,072 samples) to assess how both methods behave as the density of the parameter-space grid decreases. As summarized in Table~\ref{tab:knn_comparison}, the CNN consistently outperforms the $1$-NN baseline, with the advantage increasing as the training set is reduced, indicating that, within the explored design space, the CNN learns generalizable relationships between spectral response and geometric parameters, rather than relying on the density of the training grid.

\begin{table}[!t]
\centering
\caption{MAPE comparison between the CNN and a 1-NN baseline across different training set sizes, averaged over 5 random seeds}
\label{tab:knn_comparison}
\begin{tabular}{lccc}
\hline
\textbf{Training set} & \textbf{CNN MAPE} & \textbf{1-NN MAPE}\\
\hline
100\% (31,072) & 0.921 $\pm$ 0.138\% & 2.778\% \\
50\% (15,536) & 1.129 $\pm$ 0.237\% & 4.194 $\pm$ 0.260\% \\
25\% (7,768) & 1.579 $\pm$ 0.215\% & 5.817 $\pm$ 0.649\%\\
12.5\% (3,884) & 2.393 $\pm$ 0.202\% & 8.128 $\pm$ 1.461\%\\
\hline
\end{tabular}
\end{table}

It is worth noting that Adibnia et al. \cite{adibnia2025}, while predicting physical grating parameters directly, do not report quantitative error metrics for the predicted parameters, relying instead on visual spectral comparisons for validation. In contrast, the present work provides systematic quantitative validation across 36 hold-out configurations.

\subsection{Representative Validation Cases}
\label{sec:spectral_validation}

\begin{figure*}[p]
\centering
\setlength{\fboxsep}{0pt}
\setlength{\fboxrule}{0pt}
\begin{tabular}{@{}c@{\hspace{0.02\textwidth}}c@{}}
\makebox[0.42\textwidth][r]{%
    \includegraphics[width=0.42\textwidth]{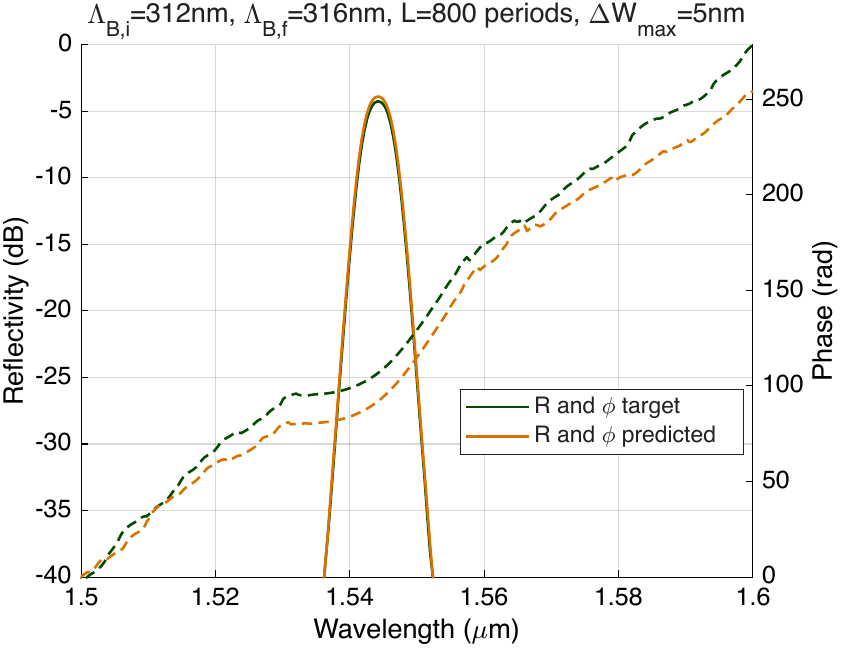}%
    \llap{\raisebox{0.1cm}{(a)\hspace{0.1cm}}}}
&
\makebox[0.42\textwidth][r]{%
    \includegraphics[width=0.42\textwidth]{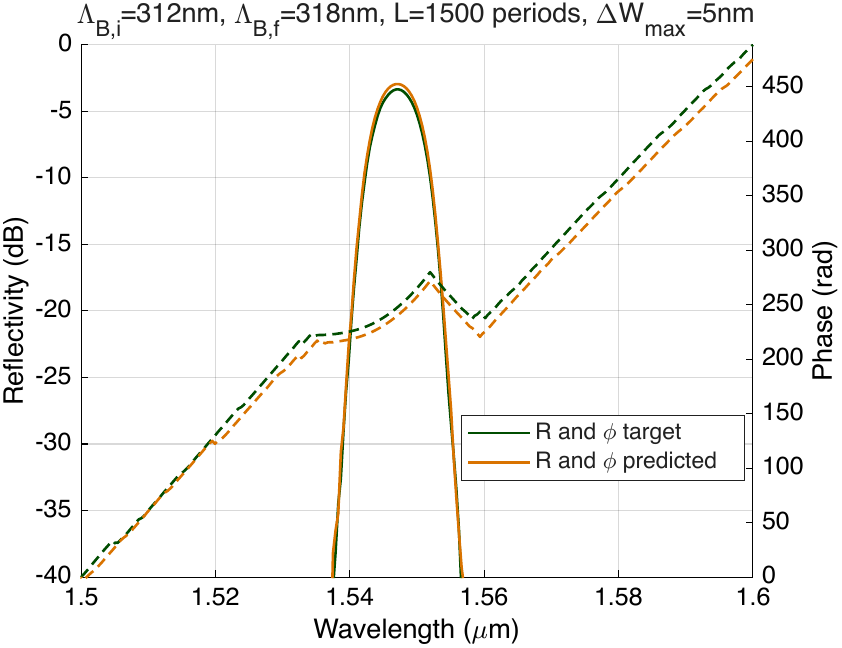}%
    \llap{\raisebox{0.1cm}{(b)\hspace{0.1cm}}}}
\\[0.3em]
\makebox[0.42\textwidth][r]{%
    \includegraphics[width=0.42\textwidth]{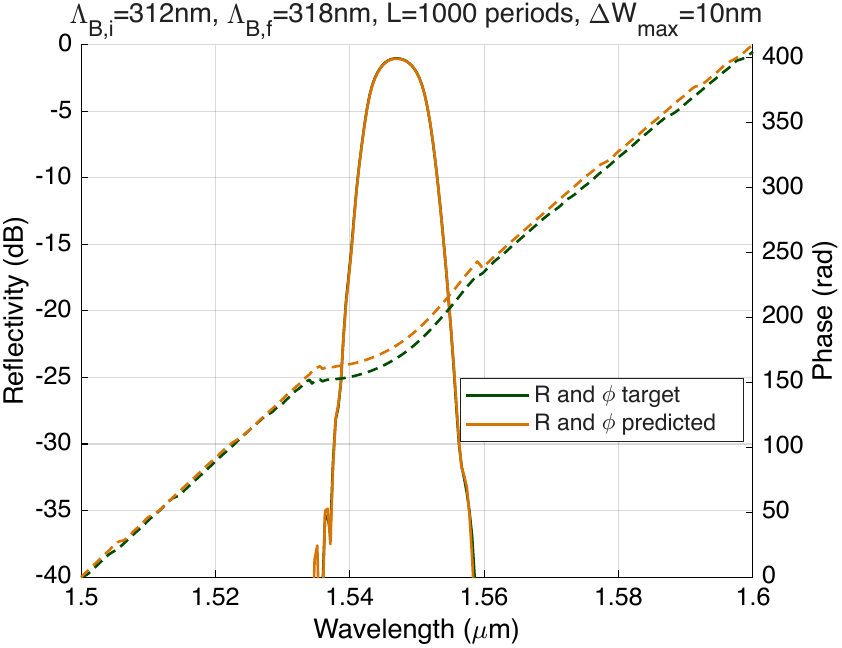}%
    \llap{\raisebox{0.1cm}{(c)\hspace{0.1cm}}}}
&
\makebox[0.42\textwidth][r]{%
    \includegraphics[width=0.42\textwidth]{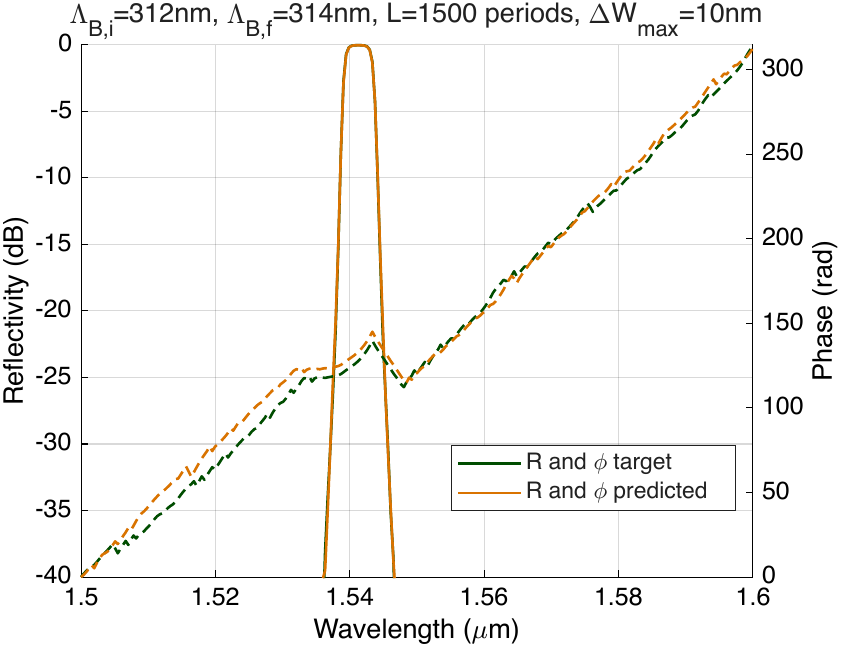}%
    \llap{\raisebox{0.1cm}{(d)\hspace{0.1cm}}}}
\\[0.3em]
\makebox[0.42\textwidth][r]{%
    \includegraphics[width=0.42\textwidth]{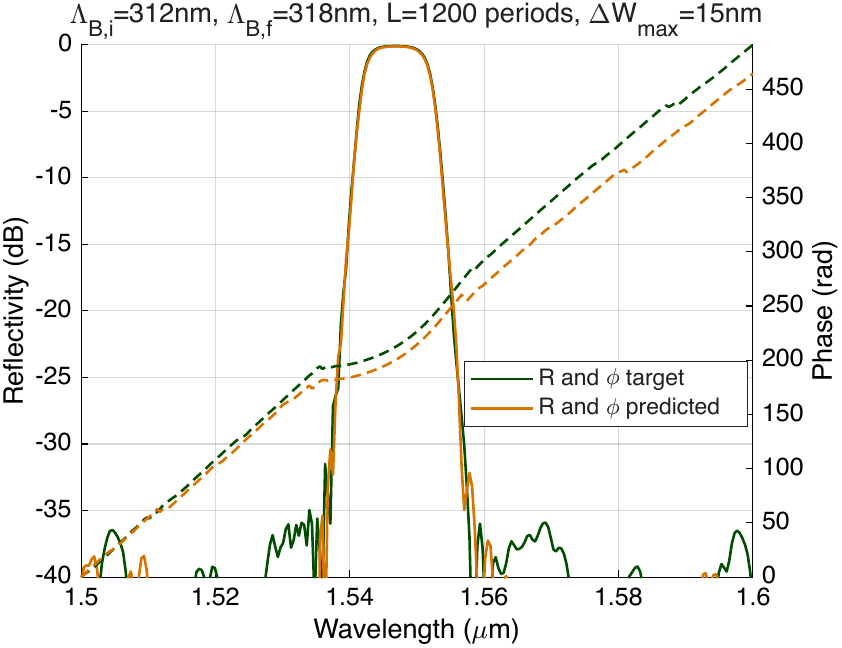}%
    \llap{\raisebox{0.1cm}{(e)\hspace{0.1cm}}}}
&
\makebox[0.42\textwidth][r]{%
    \includegraphics[width=0.42\textwidth]{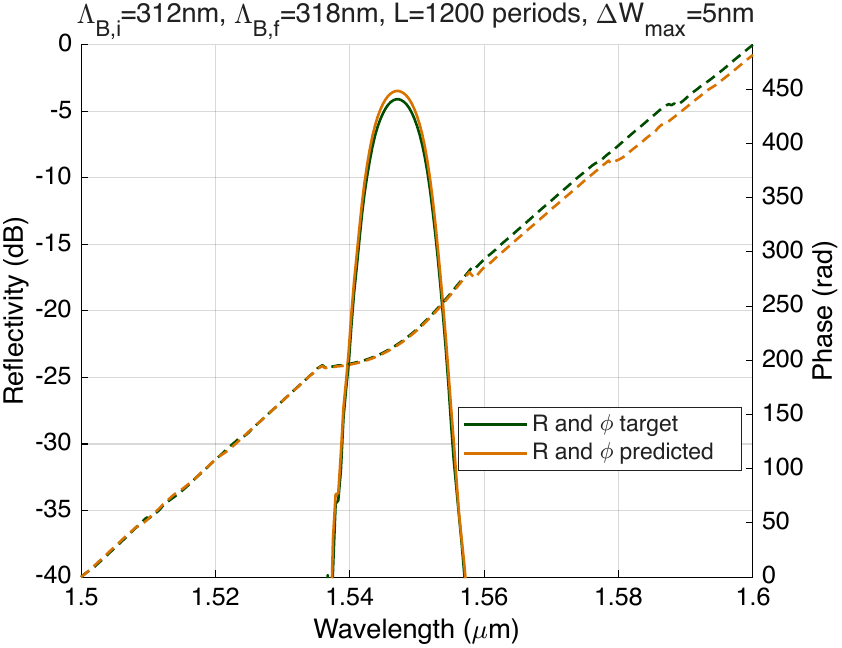}%
    \llap{\raisebox{0.1cm}{(f)\hspace{0.1cm}}}}
\\[0.2em]
\makebox[0.42\textwidth][r]{%
    \includegraphics[width=0.42\textwidth]{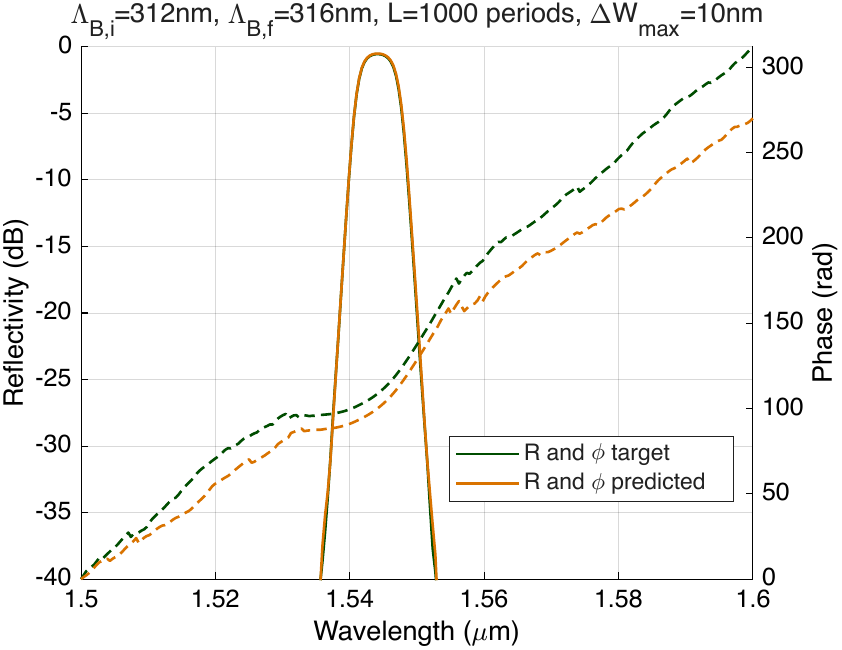}%
    \llap{\raisebox{0.1cm}{(g)\hspace{0.1cm}}}}
&
\makebox[0.42\textwidth][r]{%
    \includegraphics[width=0.42\textwidth]{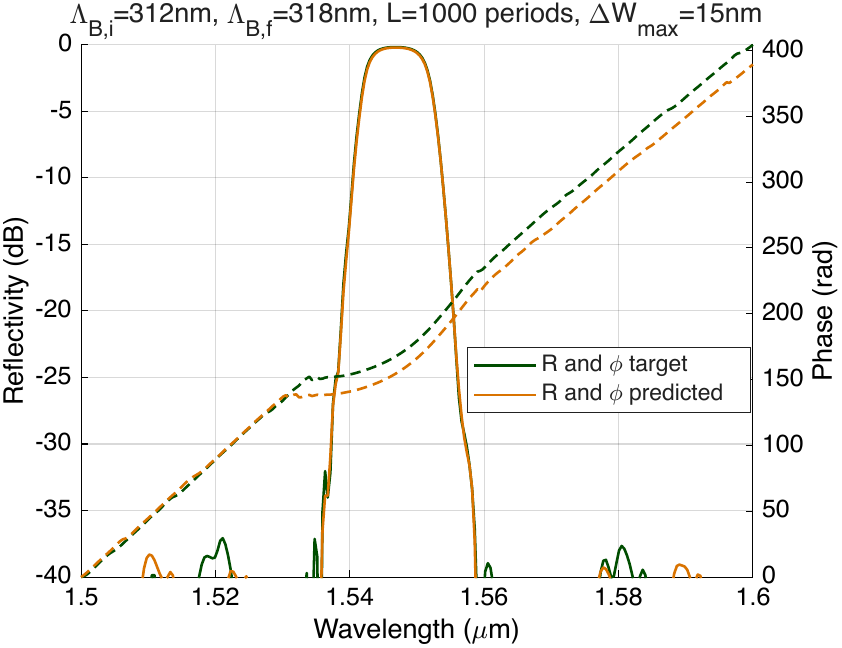}%
    \llap{\raisebox{0.1cm}{(h)\hspace{0.1cm}}}}
\end{tabular}
\caption{Representative validation cases showing comparison between target and predicted spectral responses. Solid lines represent reflectivity (left axis), dashed lines represent phase (right axis).}
\label{fig:validation_cases}
\end{figure*}

Fig.~\ref{fig:validation_cases} presents eight representative cases selected from the 36 hold-out test configurations, covering the entire range of geometric parameters explored in this work. The cases include variations in perturbation width ($\Delta W_{\max} = 5, 10, 15$~nm), grating length ($L = 800, 1000, 1200, 1500$ periods) and chirp magnitude ($\Lambda_{B,f} = 314, 316, 318$~nm with fixed $\Lambda_{B,i} = 312$~nm).

All 36 validation cases produce spectral responses suitable for practical device implementation, successfully capturing the essential characteristics of the target designs. Table~\ref{tab:spectral_metrics} quantifies the spectral agreement across all 36 hold-out cases using five metrics: Bragg wavelength shift, reflectivity RMS error within the main reflection band, 3-dB bandwidth error, sidelobe suppression error, and phase slope error. All metrics remain small on average, confirming that the reconstructed spectra closely reproduce the target spectral responses across the explored parameter space. This reconstruction constitutes a self-consistency check, confirming that the predicted geometries correctly invert the ERI-TMM forward model used for training.

\begin{table}[!t]
\centering
\caption{Spectral Agreement Metrics Across the 36 Hold-Out Cases. All values express the difference between predicted and target values.}
\label{tab:spectral_metrics}
\begin{tabular}{lcc}
\hline
\textbf{Metric} & \textbf{Mean} & \textbf{Max} \\
\hline
Bragg wavelength shift (nm) & 0.043 & 0.391 \\
Reflectivity RMS error, main band (dB) & 0.255 & 0.744 \\
3-dB bandwidth error (nm) & 0.054 & 0.391 \\
Sidelobe suppression error (dB) & 0.315 & 1.120 \\
Phase slope error (\%) & 2.05 & 13.34 \\
\hline
\end{tabular}
\end{table}

\begin{figure}[!t]
\centering
\includegraphics[width=\columnwidth]{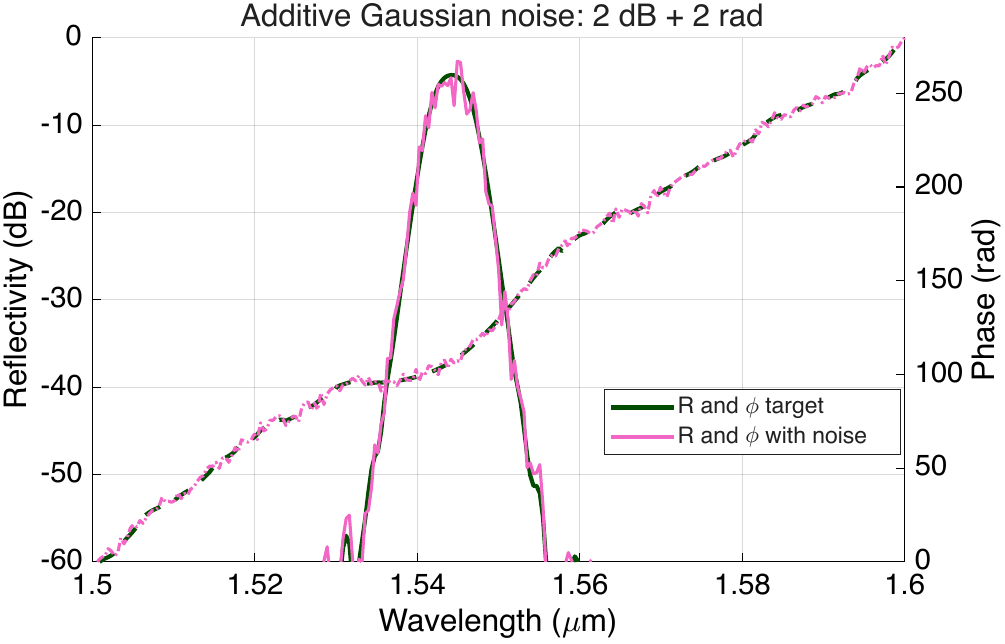}
\caption{Illustration of the most severe noise condition tested (additive Gaussian 
noise of 2~dB on reflectivity and 2~rad on phase, applied independently to each 
of the 257 spectral points), shown for a representative hold-out case 
($\Lambda_{B,i}=312$~nm, $\Lambda_{B,f}=316$~nm, $L=800$ periods, 
$\Delta W_{\max}=5$~nm). Solid lines: reflectivity (left axis). Dashed lines: 
phase (right axis).}
\label{fig:noise_example}
\end{figure}

To assess robustness under conditions more representative of real device measurements, two complementary studies were conducted using the already-trained network without retraining. The first study evaluated the effect of additive Gaussian noise applied independently to each of the 257 points of both input channels; Fig.~\ref{fig:noise_example} illustrates the most severe condition tested (2~dB on reflectivity and 2~rad on phase simultaneously). The second study introduced synthetic phase-unwrapping errors as random $2\pi$ discontinuities in the phase input at inference time. Table~\ref{tab:robustness} summarizes the results of both studies. In all cases, MAPE degrades gradually rather than catastrophically, remaining below 2.5\% under the most severe conditions tested. 

\begin{table}[!t]
\centering
\caption{Robustness of MAPE under realistic input distortions (mean $\pm$ std, 
5 independently trained models).}
\label{tab:robustness}
\begin{tabular}{lc}
\hline
\textbf{Condition} & \textbf{MAPE} \\
\hline
\multicolumn{2}{l}{\textit{Additive Gaussian noise (257 points per channel)}} \\
Amplitude only (2~dB) & 1.448\% $\pm$ 0.325\% \\
Phase only (2~rad) & 1.049\% $\pm$ 0.116\% \\
Combined (1~dB + 1~rad) & 1.216\% $\pm$ 0.110\% \\
Combined (2~dB + 2~rad) & 2.110\% $\pm$ 0.101\% \\
\hline
\multicolumn{2}{l}{\textit{Phase-unwrapping errors (150 trials per condition)}} \\
1 discontinuity of $2\pi$ & 1.477\% $\pm$ 0.267\% \\
2 discontinuities of $2\pi$ & 1.732\% $\pm$ 0.255\% \\
3 discontinuities of $2\pi$ & 2.107\% $\pm$ 0.326\% \\
\hline
\multicolumn{2}{l}{\textit{Reference}} \\
Undistorted input & 0.895\% \\
\hline
\end{tabular}
\end{table}

These results demonstrate that the network not only interpolates 
successfully within the explored parameter space, but also maintains 
prediction accuracy under realistic input distortions representative of 
an experimental inverse design workflow, where the target spectrum is 
obtained from a physical measurement rather than a noise-free simulation.

\section{Conclusion}

This work has demonstrated that a DL-based framework can successfully synthesize IBGs in SOI platforms by mapping spectral responses directly to physical grating parameters, bypassing the intermediate profile reconstruction step inherent to traditional iterative methods. The ERI-TMM \cite{praena2025} proved essential as a dual-purpose tool, enabling both efficient large-scale dataset generation and immediate spectral verification of predicted designs.

Crucially, the predicted designs inherently account for the wavelength-dependent behavior of SOI platforms, a capability that LPA-based methods cannot provide. By training on data generated with the ERI-TMM, which evaluates the effective index as a function of both wavelength and local waveguide geometry, the CNN implicitly learns this dependence, ensuring that the predicted designs correctly account for chromatic dispersion.

Validation on 36 hold-out configurations demonstrates high prediction accuracy. Bragg period predictions achieve sub-nanometer precision with errors more than two orders of magnitude below typical fabrication tolerances \cite{bogaerts2019layout,selvaraja2010,zortman2010}, while grating length and perturbation width errors remain within fabrication tolerances for SOI platforms. Spectral validation across all 36 cases confirms close agreement with the target responses, with a mean Bragg wavelength shift of 0.043~nm and a mean reflectivity RMS error of 0.255~dB within the main reflection band, values that are maintained under noise conditions representative of experimental measurements.

A distinguishing feature of our approach is the incorporation of reflectivity and phase information, which serve a dual role: as input specification of the CNN and as validation criterion of the synthesized designs. Unlike previous deep learning approaches that focus primarily on reflectivity spectra \cite{adibnia2025,yu2024}, our method enables full-spectrum synthesis of IBG spectral responses. This dual-channel approach is particularly important for integrated photonics applications where phase control is critical for dispersion management and signal processing \cite{simard2015,li2023}.

Hence, the proposed framework serves as a fast and reliable complement to traditional iterative methods, providing initial designs suitable for subsequent refinement through more computationally demanding electromagnetic simulations \cite{taflove2010}. With an inference time of approximately 0.5~ms per design, independent of grating length or complexity, the proposed approach enables rapid exploration of the IBG design space.

The current framework addresses raised-cosine apodized gratings with linear chirp and corrugation width modulation. These constraints were deliberately chosen to establish a controlled dataset that works as a rigorous baseline while maintaining computational feasibility for comprehensive validation. The approach can be readily extended to different apodization functions (such as Gaussian or hyperbolic tangent profiles), alternative apodization methods (such as lateral delay modulation and phase delay modulation), and non-linearly chirped IBG designs. More broadly, the framework opens the way for the synthesis of IBG-based functional devices, including pulse shapers, optical differentiators and Hilbert transformers.

\section*{Funding}

Supported by MCIN\slash AEI\slash 10.13039\slash 501100011033, under project AI-FUSE-ROBOT (SAIA202500X163851SV0).

\section*{Declaration of Competing Interest}

The authors declare that they have no known competing financial interests or personal relationships that could have appeared to influence the work reported in this paper.

\section*{Data Availability}

The trained model and inference script are available at \url{https://github.com/japraena/synthesis_DL}. The training dataset and generation code will be deposited in a permanent repository upon publication, and are available upon reasonable request.

\bibliographystyle{IEEEtran}
\bibliography{referencias}

\end{document}